\RequirePackage{ifpdf}
\ifpdf
\else
\PassOptionsToPackage{dvipdfmx}{graphicx}
\PassOptionsToPackage{dvipdfmx}{hyperref}
\fi

\documentclass[12pt,a4paper]{article}
\usepackage{jheppub}
\allowdisplaybreaks[4]
\usepackage{amsmath,bm}
\usepackage{subcaption}
\usepackage{slashed}
\usepackage{mathrsfs}

\usepackage{color}

\title{
Energy Extraction from Kerr–AdS Black Holes by Rotating Strings: A Holographic Perspective on the Blandford–Znajek Process
}

 \author[a,b]{Yasutaka Koga,}
 \author[b,c]{Keiju Murata,}
 \affiliation[a]{Department of Physics, College of Science, Rikkyo University, Nishi-Ikebukuro, Tokyo 171-8501, Japan}
  \affiliation[b]{Department of Physics, College of Humanities and Sciences, Nihon University, Sakurajosui,
 Tokyo 156-8550, Japan}
 \affiliation[c]{Global R\&D Center for Business by Quantum-AI Technology (G-QuAT),
National Institute of Advanced Industrial Science and Technology (AIST),
Tsukuba, Ibaraki 305-8568, Japan}
\emailAdd{yasutaka.koga@rikkyo.ac.jp}
\emailAdd{murata.keiju@nihon-u.ac.jp}

\abstract{
We investigate energy extraction from Kerr--AdS$_4$ black holes
through stationary rotating strings and its holographic interpretation.
By analyzing the effective horizons on the string worldsheets,
we determine the allowed parameter region for energy extraction.
We numerically construct string solutions extending from the
AdS boundary into the black hole and demonstrate that energy
extraction is possible for both small and large black holes.
In the dual field theory, this process corresponds to the transfer
of energy and angular momentum from a rotating thermal state
to an external heavy quark.
We calculate the forces acting on the quark and find that,
in all the energy-extracting configurations examined,
the azimuthal force acts in the direction of the quark's motion,
while the transverse force is directed toward the equatorial plane.
Our results provide a holographic perspective on the
Blandford--Znajek process in terms of the interaction between
the quark and the rotating thermal state.
}

\preprint{RUP-26-39}

\begin{document}
\maketitle

\section{Introduction}
The discovery of the AdS/CFT correspondence revealed a profound connection between gravitational theories in anti-de Sitter (AdS) spacetime and quantum field theories (QFTs) on their boundaries~\cite{Maldacena:1997re,Gubser:1998bc,Witten:1998qj}. This duality has been widely employed as a powerful tool for investigating strongly coupled quantum field theories through their gravitational descriptions~\cite{Aharony:1999ti,Hartnoll:2009sz,Casalderrey-Solana:2011dxg,Natsuume:2014sfa}.
The AdS/CFT correspondence also offers an intriguing perspective in the opposite direction: how are familiar gravitational phenomena represented in the dual QFT? For instance, holographic descriptions of Einstein rings and black hole superradiance have been explored~\cite{Hashimoto:2019jmw,Hashimoto:2018okj,Kaku:2021xqp,Ishii:2022lwc}. These studies illustrate how familiar gravitational phenomena can be reinterpreted in terms of QFT, providing further insights into the nature of holographic duality.

Among the various phenomena associated with black holes,
energy extraction from rotating black holes is of particular interest.
A rotating black hole possesses rotational energy
that can be extracted through several mechanisms,
including the Penrose process~\cite{Penrose:1969pc}
and the Blandford--Znajek (BZ) process~\cite{10.1093/mnras/179.3.433}.
In particular, the BZ process extracts rotational energy
from a black hole through electromagnetic fields
and is considered a key mechanism for powering
relativistic jets in astrophysical systems.
Understanding how such energy extraction processes
are represented in the dual quantum field theory
is therefore an interesting problem
from the perspective of holography.
A holographic interpretation of a vacuum analogue of the BZ process
in the BTZ black hole spacetime was given in
Ref.~\cite{Jacobson:2017xam}.
In their setup, energy and angular momentum are transferred from a rotating
thermal state to an external charge density through a resistive coupling.

Interestingly, energy extraction from rotating black holes
can also be realized through stationary rotating strings.
Ref.~\cite{Kinoshita:2016lqd}
demonstrated that rotational energy can be extracted
from a Kerr black hole through a rigidly rotating string.
Furthermore, it was pointed out that stationary strings
share a close mathematical similarity with magnetic field
lines in force-free electrodynamics~\cite{Kinoshita:2017mio}.
This similarity provides a useful perspective
on the underlying mechanism of the BZ process,
suggesting that rotating strings can serve as
a simple model for studying energy extraction
from rotating black holes.

In the context of AdS/CFT, a fundamental string extending
from the AdS boundary into the bulk is dual to an external
heavy quark in the boundary field theory
~\cite{Maldacena:1998im,Rey:1998ik}.
Such strings extending into black holes have been
extensively studied in connection with the drag force
acting on heavy quarks in strongly coupled
plasmas~\cite{Gubser:2006bz,Herzog:2006gh}.
Drag forces in rotating plasmas have also been investigated
using strings in Kerr--AdS black hole
backgrounds~\cite{NataAtmaja:2010hd,Arefeva:2020jvo,Golubtsova:2021agl}.
In conventional holographic studies of the drag force,
energy and momentum are transferred from the boundary
quark to the black hole through the string.
On the other hand, energy extraction from Kerr--AdS
black holes through force-free electromagnetic fields
has been discussed in the slow-rotation approximation
in Ref.~\cite{Wang:2014vza}.
It is therefore interesting to investigate whether
energy extraction from rotating AdS black holes
can also be realized through strings.

In this paper, we extend the analysis of energy extraction
by rotating strings to Kerr--AdS black holes
and investigate its holographic interpretation.
We consider stationary rotating strings
whose endpoints are located on the AdS boundary
and whose other ends fall into the rotating black hole.
We analyze the effective horizons on the string worldsheets
and determine the parameter region in which
physically admissible string configurations exist.
We also investigate the shapes of the strings
and calculate the forces acting on the boundary quarks.
These forces allow us to characterize
the transfer of energy and angular momentum
between the boundary theory and the black hole.
Our results provide a holographic perspective
on energy extraction mechanisms analogous to
the BZ process.

This paper is organized as follows.
In Sec.~\ref{sec:KerrAdS}, we briefly review the Kerr--AdS$_4$ spacetime and its thermodynamic properties.
In Sec.~\ref{sec:Fsting}, we formulate the equations of motion for stationary rotating strings.
In Sec.~\ref{sec:asymp}, we analyze the asymptotic behavior of the strings and derive the forces acting on the boundary quarks, as well as the energy and angular momentum fluxes.
In Sec.~\ref{sec:allowed}, we analyze the effective horizons on the string worldsheets and determine the allowed parameter region.
In Sec.~\ref{sec:stringconfig}, we numerically construct the string solutions and evaluate the forces acting on the boundary quarks.
In Sec.~\ref{sec:BZ}, we discuss the implications of our results for the BZ process from the perspective of the AdS/CFT correspondence.
Section~\ref{sec:summary} is devoted to a summary and discussion.

\section{Kerr-AdS$_4$ spacetime}
\label{sec:KerrAdS}

The metric of the Kerr--AdS$_4$ spacetime is given by
\cite{Carter:1968ks,Hawking:1998kw,Gibbons:2004uw}
\begin{multline}
 ds^2=-\frac{\Delta}{\rho^2}\left(dt-\frac{a}{\Xi}\sin^2\theta d\phi\right)^2+\frac{\rho^2}{\Delta}dr^2\\
+\frac{\rho^2}{\Delta_\theta}d\theta^2
+\frac{\Delta_\theta\sin^2\theta}{\rho^2}\left(adt-\frac{r^2+a^2}{\Xi}d\phi\right)^2\ ,
\label{KAdS}
\end{multline}
where
\begin{equation}
\begin{split}
&\Delta=(r^2+a^2)(1+r^2)-2Mr\ ,\quad
\Delta_\theta=1-a^2\cos^2\theta\ ,\\
&\rho^2=r^2+a^2\cos^2\theta\ ,\quad
\Xi=1-a^2\ ,
\end{split}
\end{equation}
and we have set the AdS radius to unity.
The event horizon is located at $r=r_+$, where $r_+$ is the largest root of $\Delta(r)=0$. 
The spacetime possesses an event horizon if and only if
$M \geq M_e$, where the critical mass $M_e$ is given by~\cite{Hawking:1998kw}
\begin{multline}
M_e
=
\frac{1}{3\sqrt{6}}
\left[
\{(1+a^2)^2+12a^2\}^{1/2}
+2(1+a^2)
\right]\\
\times \left[
\{(1+a^2)^2+12a^2\}^{1/2}
-(1+a^2)
\right]^{1/2}.
\end{multline}
In particular, the case $M=M_e$ corresponds to an extremal black hole.

Care must be taken when discussing the asymptotic behavior of this metric near infinity. As discussed in \cite{Hawking:1998kw}, taking the naive limit $r\to\infty$ in the above coordinate system does not yield the standard AdS metric.
To make the asymptotically AdS structure manifest, we introduce new coordinates $(T,R,\Theta,\Phi)$ defined by
\begin{equation}
T=t\ ,\quad 
\Phi=\phi+at\ ,\quad 
R\cos\Theta = r \cos\theta\ ,\quad 
\Xi R^2 = \Delta_\theta r^2 + a^2\sin^2\theta\ .
\label{nonrot}
\end{equation}
In this coordinate system, the Kerr--AdS$_4$ metric takes a rather complicated form when written explicitly. However, its asymptotic form in the limit $R\to\infty$ becomes simply
\begin{equation}
 ds^2\simeq -(1+R^2)dT^2 + \frac{dR^2}{1+R^2}
 + R^2(d\Theta^2+\sin^2\Theta\, d\Phi^2)\ ,
\end{equation}
which is precisely the global AdS$_4$ metric.
Following the terminology used in \cite{Hawking:1998kw}, we shall hereafter refer to $(t,r,\theta,\phi)$ as the \textit{Kerr coordinate system} and $(T,R,\Theta,\Phi)$ as the \textit{Einstein universe coordinate system}.

The mass, angular momentum and entropy of the Kerr-AdS$_4$ are given by~\cite{Gibbons:2004ai}
\begin{equation}
 \mathcal{M}=\frac{8\pi M}{\kappa^2 \Xi^2}\ ,\quad \mathcal{J}=\frac{8\pi Ma}{\kappa^2\Xi^2}\ ,\quad
\mathcal{S}=\frac{8\pi^2(r_+^2+a^2)}{\kappa^2\Xi}\ .
\label{KerrMJS}
\end{equation}
The Hawking temperature and angular velocity of the horizon are 
\begin{equation}
\label{TH_Omega}
 T_H=\frac{r_+(1+a^2+3r_+^2-a^2/r_+^2)}{4\pi(r_+^2+a^2)}\ ,\quad \Omega = \frac{a(1+r_+^2)}{r_+^2+a^2}\ .
\end{equation}
They satisfy the first law of black hole mechanics:
\begin{equation}
 d\mathcal{M} = T_H d\mathcal{S} + \Omega d\mathcal{J}\ .
\end{equation}
The Gibbs free energy of the Kerr--AdS$_4$ black hole is given by
\begin{equation}
    G=\mathcal{M}-T_H\mathcal{S}-\Omega\mathcal{J}
    =\frac{2\pi(1-r_+^2)(r_+^2+a^2)}
    {\kappa^2 r_+\Xi}\ .
\end{equation}
This is related to the regularized Euclidean on-shell action
$I_4$, measured relative to pure AdS, through
$G=T_H I_4$~\cite{Gibbons:2004ai}.
For $r_+<1$, the Gibbs free energy is positive,
and thermal AdS is thermodynamically favored over
the Kerr--AdS$_4$ black hole.
Conversely, for $r_+>1$, the black hole is thermodynamically
favored.
The Hawking--Page transition thus occurs at $r_+=1$.

In this work, we are interested not only in the holographic
interpretation but also in the energy extraction mechanism
from a general relativistic perspective.
We therefore include small black holes with $r_+<1$
in our analysis, even though they are thermodynamically
disfavored.
As we will show, energy extraction can occur for both
small and large black holes.
When discussing the holographic interpretation in the
context of AdS/CFT, however, we will mainly focus on
the thermodynamically favored regime $r_+>1$.

\section{Fundamental string in Kerr-AdS$_4$ spacetime}
\label{sec:Fsting}

Let us consider the fundamental string in the Kerr-AdS$_4$ spacetime introduced in the previous section. Its dynamics is governed by the following Nambu-Goto action:
\begin{equation}
    S_\text{NG}=-\frac{1}{2\pi \alpha'}\int d^2\sigma \sqrt{-h}\ ,
    \label{NGaction}
\end{equation}
where $h_{ab}$ denotes the induced metric on the string worldsheet, and $h$ is its determinant.
We consider a stationary rotating string whose worldsheet is tangent to the helical Killing vector
\begin{equation}
\xi=\partial_T + \omega \partial_\Phi
= \partial_t + (\omega-a)\partial_\phi \ .
\end{equation}
We adopt the target-space coordinate $t$ as one of the worldsheet coordinates and denote the other coordinate by $\sigma$. Using these worldsheet coordinates, the string embedding in the Kerr coordinate system is written as
\begin{equation}
    \phi=(\omega-a) t  + \varphi(\sigma)\ ,\quad 
    r=r(\sigma)\ ,\quad
    \theta=\theta(\sigma)\ .
    \label{embbeding}
\end{equation}
The induced metric $h_{ab}$ can then be explicitly written as 
\begin{align}
&F(r,\theta)\equiv -h_{tt}
=\frac{1}{\rho^2}
\bigg[
\left(1 - \frac{a(\omega -a)\sin^2\theta}{\Xi}\right)^2\Delta \nonumber\\
&\hspace{5cm}-
\left(a - \frac{(\omega-a)(r^2+a^2)}{\Xi}\right)^2\Delta_\theta \sin^2\theta
\bigg]\ ,
\label{Fdef}
\\
&h_{t\sigma}=\frac{\sin^2\theta\,\varphi'}{\rho^2\Xi}
\bigg[
a\Delta
\left(1-\frac{a(\omega-a)\sin^2\theta}{\Xi}
\right)
\nonumber\\
&\hspace{5cm}
-(r^2+a^2)\Delta_\theta
\left(a-\frac{(\omega-a)(r^2+a^2)}{\Xi}
\right)
\bigg]\ ,\label{hts}\\
&h_{\sigma\sigma}
=\rho^2\left(
\frac{r'^2}{\Delta}
+\frac{\theta'^2}{\Delta_\theta}
\right)
+\frac{\sin^2\theta}{\rho^2\Xi^2}
\left[
(r^2+a^2)^2\Delta_\theta
-a^2\Delta\sin^2\theta
\right]\varphi'^2\ .
\label{hss}
\end{align}
Here, a prime denotes differentiation with respect to $\sigma$.
Substituting the above expressions into the action~(\ref{NGaction}), we obtain
\begin{equation}
    S_\text{NG}=-\frac{1}{2\pi \alpha'}\int dt d\sigma\sqrt{
    F\rho^2 \left(\frac{r'{}^2}{\Delta} + \frac{\theta'^2}{\Delta_\theta}\right)+\frac{\Delta\Delta_\theta}{\Xi^2}\sin^2\theta \varphi'{}^2
    }\ .
\end{equation}
The above action is equivalent to the action for a geodesic in a three-dimensional space equipped with the following effective metric (see, e.g., Ref.~\cite{Frolov:1988zn}):
\begin{equation}
    ds^2_\text{eff}=g^\text{eff}_{ij}dx^i dx^j=F\rho^2\left(\frac{dr^2}{\Delta} + \frac{d\theta^2}{\Delta_\theta}\right)+\frac{\Delta\Delta_\theta}{\Xi^2}\sin^2\theta d\varphi^2\ .
    \label{effmetric}
\end{equation}
From here on, we choose $\sigma$ to be an affine parameter. Namely, we impose
\begin{equation}
g^\text{eff}_{ij}
\frac{dx^i}{d\sigma}
\frac{dx^j}{d\sigma}
=F\rho^2\left(\frac{r'{}^2}{\Delta} + \frac{\theta'{}^2}{\Delta_\theta}\right)+\frac{\Delta\Delta_\theta}{\Xi^2}\sin^2\theta \varphi'{}^2
=1 \ .
\label{affin_cond}
\end{equation}
Since the effective geometry possesses the Killing vector $\partial_\varphi$, we can define the conserved ($\sigma$-independent) quantity $q$ as
\begin{equation}
    q=-\frac{\Delta\Delta_\theta}{\Xi^2}\sin^2\theta \varphi'\ .
    \label{qdef}
\end{equation}
Once $r(\sigma)$ and $\theta(\sigma)$ are determined, $\varphi(\sigma)$ can also be obtained by integrating the above equation. Although the physical meaning of $q$ is not yet clear at this stage, we will later see that it corresponds to the angular momentum flux flowing along the string.

The equations determining $r(\sigma)$ and $\theta(\sigma)$ are given by the geodesic equations on the effective geometry as
\begin{align}
&r''=-\frac{\Delta}
{2F\rho^2} \left(\frac{r'^2}{\Delta}-\frac{\theta'^2}{\Delta_\theta}\right)
(F\rho^2)_{,r}
-\frac{r'\theta'}{F\rho^2}
(F\rho^2)_{,\theta}
\nonumber\\
&\hspace{8cm}
+\frac{\Delta_{,r}}{2\Delta}r'^2
+\frac{\Xi^2q^2\Delta_{,r}}
{2F\rho^2\Delta_\theta\Delta\sin^2\theta}\ ,\label{reom}\\
&\theta''=\frac{\Delta_\theta}
{2F\rho^2} \left(\frac{r'^2}{\Delta}-\frac{\theta'^2}{\Delta_\theta}\right)
(F\rho^2)_{,\theta}
-\frac{r'\theta'}{F\rho^2}(F\rho^2)_{,r}
\nonumber\\
&\hspace{5cm}
+\frac{\Delta_{\theta,\theta}}{2\Delta_\theta}\theta'^2
+\frac{\Xi^2q^2}{2F\rho^2\Delta\sin^2\theta}
\left(
\frac{\Delta_{\theta,\theta}}{\Delta_\theta}
+2\cot\theta
\right)\ .\label{thetaeom}
\end{align}
Here, the subscripts $,r$ and $,\theta$ denote partial derivatives with respect to $r$ and $\theta$, respectively.

\section{Asymptotic behavior of strings and forces on boundary quarks}
\label{sec:asymp}

To obtain the asymptotic solution for the string embedding near infinity, let us expand variables on  the worldsheet as 
\begin{equation}
    r(\sigma)=\sum_{n=-1}^\infty \frac{r_n}{\sigma^n}\ ,\quad
    \theta(\sigma)=\sum_{n=0}^\infty \frac{\theta_n}{r(\sigma)^n}\ ,\quad
    \varphi(\sigma)=\sum_{n=0}^\infty \frac{\varphi_n}{r(\sigma)^n}\ .
    \label{expand}
\end{equation}
Here, we note that, in order to simplify the expressions below, $r$ is expanded in terms of $\sigma$, whereas $\theta$ and $\phi$ are expanded in terms of $r(\sigma)$.
Using the freedom of constant shifts of $\sigma$, we can set $r_0=0$. 
Substituting the above expansions into Eqs.~(\ref{affin_cond}), (\ref{qdef}), (\ref{reom}) and (\ref{thetaeom}), and determining the coefficients recursively order by order in $\sigma$, we obtain
\begin{equation}
    \begin{split}
        &r_{-1}=\left(
\frac{
\Xi
}{\Delta_{\theta_0}
-\omega^2\sin^2\theta_0
}\right)^{1/2}\ ,\quad 
r_1=-\frac{
(a^2-\omega^2)r_{-1}
\Delta_{\theta_0}
\sin^2\theta_0}{2\Xi}\ ,\\
&\theta_1=0\ ,\quad 
\theta_2=-\frac{
(a^2-\omega^2)r_{-1}^2 \Delta_{\theta_0}
\sin\theta_0 \cos\theta_0
}{2\Xi} \ ,\\
&\varphi_1=\varphi_2=0\ ,\quad \varphi_3=\frac{\Xi^2 q}{3r_{-1}\Delta_{\theta_0} \sin^2\theta_0}\ ,
    \end{split}
    \label{varphiexpand}
\end{equation}
where $\Delta_{\theta_0}=\Delta_{\theta}|_{\theta=\theta_0}$.
The parameters $\theta_0$, $\theta_3$, $\varphi_0$, and $q$ correspond to the freedom in the initial conditions at infinity and are not determined by the asymptotic expansion. All the other coefficients in the asymptotic expansion can be expressed in terms of these four parameters.

As is often the case in the context of AdS/CFT, the subleading terms in the asymptotic expansion, $\theta_3$ and $\varphi_3$ (or equivalently $q$), correspond to expectation values of physical quantities in the boundary theory. Let $X^i(\tau)$ ($i=T,\Theta,\Phi$) denote the trajectory of the string endpoint on the AdS boundary in the Einstein universe coordinate system. Here, $\tau$ is the proper time of the string endpoint. Treating the on-shell action $S$ as a functional of $X^i(\tau)$, the variation with respect to $X^i(\tau)$ gives the covariant force (3-force) acting on the string endpoint (quark) as
\begin{equation}
    f_i(\tau) = \frac{\delta S[X(\tau)]}{\delta X^i(\tau)}\ .
\end{equation}
In Appendix~\ref{sec:force_app}, we relate the force defined above to the coefficients in the asymptotic expansion of the string embedding. The result is given as 
\begin{equation}
\begin{split}
&f_T= -\frac{1}{2\pi \alpha'}\frac{\omega q}{\sqrt{1-\omega^2\sin^2\theta_0/\Delta_{\theta_0}}}\ ,\\
&f_\Theta = 
    \frac{3}{2\pi \alpha'} \frac{\sqrt{\Delta_{\theta_0}}}{\Xi}\theta_3\ ,\\
&f_\Phi=\frac{1}{2\pi \alpha'}\frac{q}{\sqrt{1-\omega^2\sin^2\theta_0/\Delta_{\theta_0}}} \ .
\end{split}
\label{Fformula0}
\end{equation}
Note that the trajectory of the quark is prescribed
externally, and the force computed here is the renormalized
force exerted by the dual field theory on the quark, rather
than the external force required to maintain its trajectory.
Although coefficients of the asymptotic expansion are defined in the Kerr coordinate system, the force is defined in the Einstein universe coordinate system. Therefore, the above relation is derived by carefully taking into account the transformation between the two coordinate systems.

From this force, the energy and angular momentum injected into the black hole are obtained as 
\begin{equation}
\frac{dE}{dT}=\frac{d\tau}{dT} f_T\ ,\quad 
\frac{dJ}{dT}=-\frac{d\tau}{dT} f_\Phi\ .
\end{equation}
These equations are derived in Appendix~\ref{sec:WTI}. The relation between the coordinate time $T$ and proper time $\tau$ is given by
\begin{equation}
    \frac{dT}{d\tau} = \frac{1}{\sqrt{1-\omega^2 \sin^2\Theta_0}} = \frac{1}{\sqrt{1-\omega^2 \sin^2\theta_0/\Delta_{\theta_0}}}\ .
\end{equation}
The trajectory of the quark on the AdS boundary must be timelike,
which requires $1-\omega^2\sin^2\Theta_0>0$.
Note that even for $|\omega|>1$, this condition can be satisfied
if the quark is sufficiently close to the rotational axis.
Therefore, the energy and angular momentum flowing into the black hole from the string per unit time can be written simply as
\begin{equation}
\frac{dE}{dT}=-\frac{\omega q}{2\pi \alpha'},\quad 
\frac{dJ}{dT}=-\frac{q}{2\pi \alpha'}\ .
\label{EJextract}
\end{equation}
It follows that, when $\omega q$ takes a positive value, energy can be extracted from the black hole through the string. The above relations also show that the conserved quantity $q$ has the physical interpretation of the angular momentum extracted from the black hole per unit time, up to the normalization factor $1/(2\pi\alpha')$.

\section{Effective horizon and allowed parameter region}
\label{sec:allowed}

We first discuss the physical meaning of the surface defined by $F=0$.
This surface, on which the helical Killing vector becomes null, is called a light surface.
The intersection of the string worldsheet with the light surface corresponds to a Killing horizon of the induced metric on the worldsheet, which we refer to as the effective horizon.
As discussed in Ref.~\cite{Kinoshita:2016lqd},
the surface $F=0$ can be classified as either a black-hole-type
future horizon or a white-hole-type past horizon,
depending on the causal structure of the worldsheet.

To distinguish these two cases, we consider null geodesics
on the string worldsheet.
The induced metric on the worldsheet can be written as
$h_{ab}d\sigma^ad\sigma^b=-Fdt^2+2h_{t\sigma}dtd\sigma+h_{\sigma\sigma}d\sigma^2$. 
The null condition at $F=0$ then yields
\begin{equation}
\frac{d\sigma}{dt}=0,\ 
-\frac{2h_{t\sigma}}{h_{\sigma\sigma}}\ .
\end{equation}
Here, we assume that $\sigma$ increases toward the exterior
of the black hole.
For a black-hole-type horizon, future-directed null geodesics
must either remain on the horizon or propagate toward its interior.
Therefore, the condition
$d\sigma/dt\leq 0$ must be satisfied at the horizon.
Since $h_{\sigma\sigma}>0$ (note that the last term in
Eq.~(\ref{hss}) is proportional to $g_{\phi\phi}$ and is therefore nonnegative), this requires
\begin{equation}
h_{t\sigma}>0\ .
\end{equation}
On the other hand, when $h_{t\sigma}<0$,
future-directed null geodesics can propagate outward
from the horizon, indicating a white-hole-type horizon.
In this work, we focus on the physical situation in which
the string continuously falls into the black hole.
We therefore restrict our attention to solutions with
$h_{t\sigma}>0$, corresponding to a black-hole-type
worldsheet horizon, and do not consider white-hole-type
solutions.

Let $(r_h,\theta_h)$ denote a point satisfying
$F(r_h,\theta_h)=0$.
At this point, the affine condition~(\ref{affin_cond})
and the definition of the conserved quantity $q$ in
Eq.~(\ref{qdef}) yield
\begin{equation}
    q^2=\left.
    \frac{\Delta\Delta_\theta\sin^2\theta}{\Xi^2}
    \right|_h\ ,
\label{q_at_h}
\end{equation}
where $|_h$ denotes evaluation at $r=r_h$ and
$\theta=\theta_h$.
Combining this relation with the explicit expression
for $F$ in Eq.~(\ref{Fdef}), eliminating $\Delta_\theta$,
and solving for $\omega$, we obtain
\begin{equation}
    \omega=a+
    \frac{\Xi(\Delta\pm \Xi q a)}
    {a\Delta\sin^2\theta
    \pm \Xi q(r^2+a^2)}
    \bigg|_h\ ,
\label{omega_at_h}
\end{equation}
where the upper and lower signs are taken consistently.
Substituting Eqs.~\eqref{qdef}, \eqref{q_at_h}, and \eqref{omega_at_h} into Eq.~\eqref{hts}, we get a simple result,
\begin{align}
    \left.h_{t\sigma}\right|_h=\mp1,
\end{align}
where the upper/lower sign corresponds to that in Eq.~\eqref{omega_at_h}.
As we focus on a black-hole-type worldsheet horizon, we take the branch,
\begin{equation}
    \omega=a+
    \frac{\Xi(\Delta- \Xi q a)}
    {a\Delta\sin^2\theta
    - \Xi q(r^2+a^2)}
    \bigg|_h\ .
\label{omega_at_h_bhbranch}
\end{equation}
The two equations~\eqref{q_at_h} and \eqref{omega_at_h_bhbranch} determine the parameters
$\omega$ and $q$ for a given horizon location
$(r_h,\theta_h)$, and vice versa.

The physically allowed region in the $(\omega,q)$ parameter space
can be determined by the following procedure.
We first define the domain
\begin{equation}
D=\left\{(r_h,\theta_h)\mid r_h>r_+,\ 0<\theta_h\leq \frac{\pi}{2}\right\},
\end{equation}
where $r_+$ denotes the event horizon radius of the Kerr-AdS
black hole. Owing to the equatorial reflection symmetry, we can restrict our attention to the northern hemisphere ($0<\theta_h\leq\pi/2$) without loss of generality.
For each point $(r_h,\theta_h)\in D$,
we determine the corresponding values of $\omega$ and $q$
using Eqs.~(\ref{q_at_h}) and (\ref{omega_at_h_bhbranch}).
Since Eq.~(\ref{q_at_h}) admits two signs for $q$, we repeat this procedure twice and obtain the physically allowed region of $(\omega,q)$.

\begin{figure}[h]
  \centering
  \begin{minipage}{.30\linewidth}
    \centering
    \includegraphics[width=\linewidth]{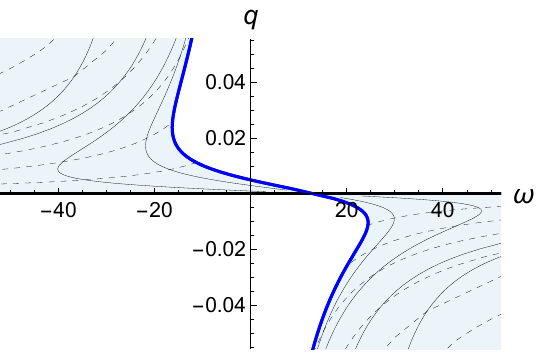}
    \subcaption{
      \begin{tabular}[t]{@{}l@{}}
        $M=0.01,\ a=0.005$, \\
        ($r_+=0.0187$)
      \end{tabular}}
    \includegraphics[width=\linewidth]{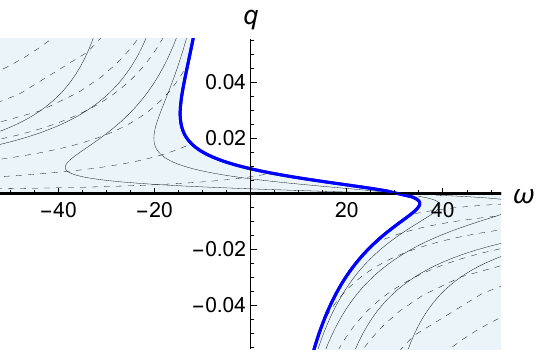}
    \subcaption{
      \begin{tabular}[t]{@{}l@{}}
        $M=0.01,\ a=0.009$, \\
        ($r_+=0.0144$)
      \end{tabular}}
  \end{minipage}
  \hspace{2mm}
  \begin{minipage}{.30\linewidth}
    \centering
    \includegraphics[width=\linewidth]{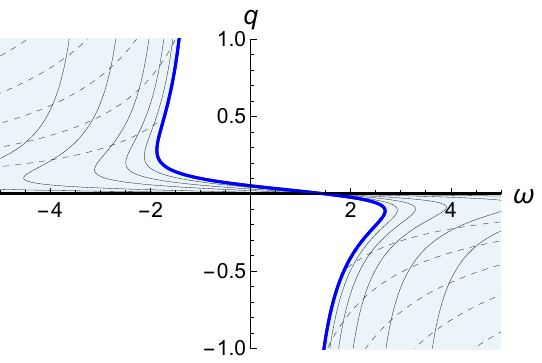}
    \subcaption{
      \begin{tabular}[t]{@{}l@{}}
        $M=0.1,\ a=0.05$, \\
        ($r_+=0.180$)
      \end{tabular}}
    \includegraphics[width=\linewidth]{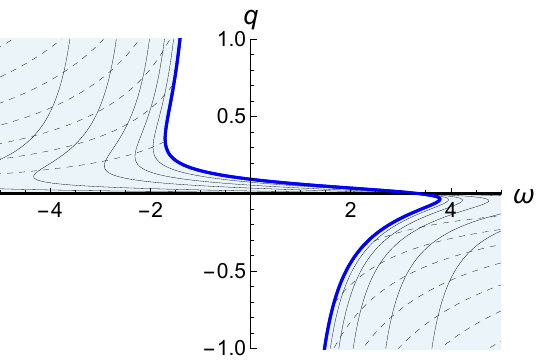}
    \subcaption{
      \begin{tabular}[t]{@{}l@{}}
        $M=0.1,\ a=0.09$, \\
        ($r_+=0.137$)
      \end{tabular}}
  \end{minipage}
  \hspace{2mm}
  \begin{minipage}{.30\linewidth}
    \centering
    \includegraphics[width=\linewidth]{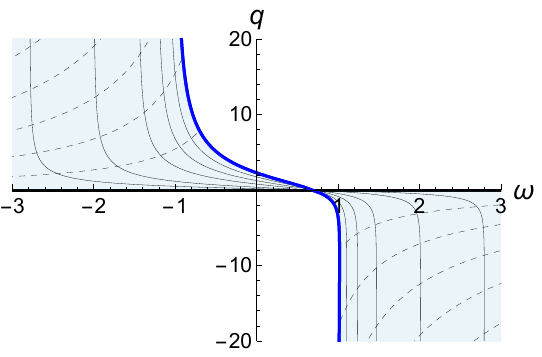}
    \subcaption{
      \begin{tabular}[t]{@{}l@{}}
        $M=2,\ a=0.5$, \\
        ($r_+=1.30$)
      \end{tabular}}
    \includegraphics[width=\linewidth]{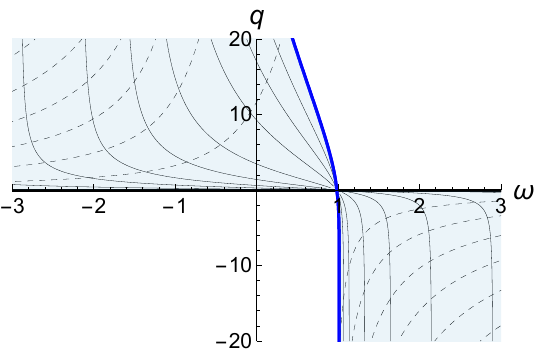}
    \subcaption{
      \begin{tabular}[t]{@{}l@{}}
        $M=2,\ a=0.9$, \\
        ($r_+=1.09$)
      \end{tabular}}
  \end{minipage}
  \caption{The allowed region of $(\omega,q)$ for different $M$ and $a$
  in units where the AdS radius is unity.
  The thick lines are the boundaries of the allowed region,
  beyond which $(\omega,q)$ is not obtained from $(r_h,\theta_h)\in D$.
  The thin solid and dashed curves are for constant $\theta_h$ and $r_h$,
  respectively.
  For $M=0.01,\ 0.1$, the extremal values of the spin are
  $a\sim0.01,\ 0.099$, respectively, where $r_+<1$.
  For $M=2$, we have $r_+>1$ throughout the physical
parameter range $0\leq a<1$.}
  \label{fig:allowed_omgq}
\end{figure}

The resulting allowed region is shown in Fig.~\ref{fig:allowed_omgq}.
The allowed region exists mostly in the second and fourth quadrants. 
However, in all panels, a triangular portion of the allowed region extends into the first quadrant ($\omega>0$, $q>0$). 
According to Eq.~\eqref{EJextract}, both energy and angular momentum are extracted from the black hole through the string in this region. We should emphasize that the allowed region obtained here is based solely on a local analysis around the effective horizon.
Even if $(\omega,q)$ lies within the allowed region, the corresponding string does not necessarily extend all the way to the AdS boundary.
Indeed, we have numerically confirmed the existence of such cases.
Nevertheless, in the next section, we will explicitly demonstrate the existence of strings that extend to the AdS boundary and extract energy from the black hole, for both small and large black holes.
In Appendix D, we also show that energy-extracting
strings can, in principle, extend in any direction toward
the AdS boundary if $r_+>1$.
The boundary of the allowed region along the $\omega$-axis (i.e., $q=0$) corresponds to the simultaneous limit $r_h\to r_+$ and $\theta_h\to 0$, with $\Delta(r_h)/\sin^2\theta_h$ held fixed at a finite value.
The other boundary (shown in blue) corresponds to $\theta_h=\pi/2$.
This gives the upper bound of $q$ in the region $\omega q>0$.
Since the extracted energy is proportional to $\omega q$, the extraction is more efficient for strings sticking the black hole near the equatorial plane.
The intersection of the boundary $\theta_h=\pi/2$ and the $\omega$ axis is given by $\omega=\Omega$. The structure is qualitatively similar to the result in the asymptotically flat case~\cite{Kinoshita:2016lqd}. However, the difference is that the allowed region extends toward the infinitely far region of the second and fourth quadrants in this asymptotically AdS case. It corresponds to the limit $r_h\to\infty$.

For $M=2$ and $a<1$, $r_+>1$ and the black hole is thermodynamically favored. The limit $a\to 1-0$ corresponds to $r_+\to1+0$ and the region for positive energy extraction, the allowed region with $\omega>0$ and $q>0$, is enlarged.
This suggests that energy extraction from the dual field theory is possible by appropriately moving the quark, even in the thermodynamically favored regime.

\section{String configurations and forces on boundary quarks}
\label{sec:stringconfig}

We now solve the equations of motion to determine the string configuration. We integrate the equations outward from the effective horizon toward the AdS boundary. To perform the integration, we need to specify appropriate
initial conditions at the effective horizon.
Let $\sigma=\sigma_0$ denote the location of the effective
horizon, where $r(\sigma_0)=r_h$ and
$\theta(\sigma_0)=\theta_h$.
For $r''$ and $\theta''$ to remain finite at the effective
horizon, the terms proportional to $1/F$ on the right-hand
sides of Eqs.~\eqref{reom} and \eqref{thetaeom}
must vanish.
These regularity conditions determine the derivatives
$r'$ and $\theta'$ at the effective horizon.
Using Eq.~\eqref{q_at_h} to eliminate $q^2$,
the regularity conditions reduce to a system of
two coupled quadratic equations, which can be solved
analytically.
The resulting initial conditions are
\begin{equation}
    \frac{r'}{\sqrt{\Delta}}\bigg|_{\sigma=\sigma_0}=\sqrt{\frac{A+C}{2}}\bigg|_{\sigma=\sigma_0}\ ,\quad 
    \frac{\theta'}{\sqrt{\Delta_\theta}}\bigg|_{\sigma=\sigma_0}= B\sqrt{\frac{2}{A+C}}\bigg|_{\sigma=\sigma_0}\ ,
\end{equation}
where we define
\begin{equation}
\begin{split}
    &A=\mathcal{N}\{(F\rho^2)_{,r}\Delta_{,r}-(F\rho^2)_{,\theta}\left(\Delta_{\theta,\theta}+2\Delta_\theta\cot\theta\right)\}\ ,\\
    &B=\mathcal{N}\frac{\Delta (F\rho^2)_{,r}\left(\Delta_{\theta,\theta}+2\Delta_\theta\cot\theta\right)+\Delta_\theta (F\rho^2)_{,\theta}\Delta_{,r}}
    {2\sqrt{\Delta\Delta_\theta}}\ ,\\
    &C^2=\mathcal{N} \left\{
\frac{\Delta_{,r}^2}{\Delta}
+
\frac{\left(\Delta_{\theta,\theta}
+2\Delta_\theta\cot\theta\right)^2}{\Delta_\theta}\right\}\ ,\quad 
\mathcal{N}^{-1}=\Delta (F\rho^2)_{,r}^2+\Delta_\theta (F\rho^2)_{,\theta}^2\ .
\end{split}
\end{equation}
Here, $C$ is taken to be the positive square root,
and we choose the branch with $r'(\sigma_0)>0$,
corresponding to integration toward the AdS boundary.

\begin{figure}[h]
  \centering
  \begin{minipage}{.30\linewidth}
    \centering
    \includegraphics[width=\linewidth]{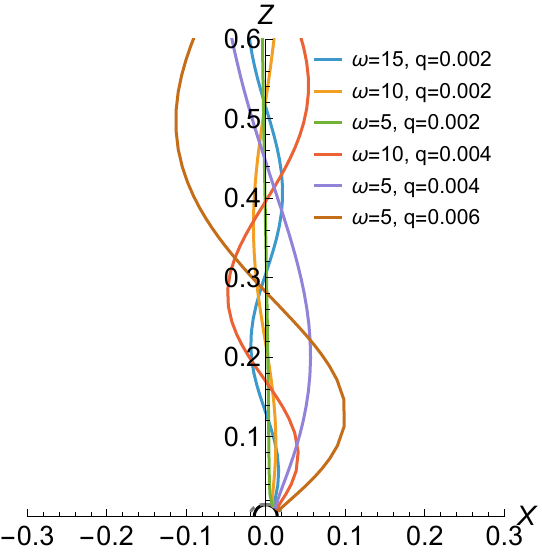}
    \includegraphics[width=\linewidth]{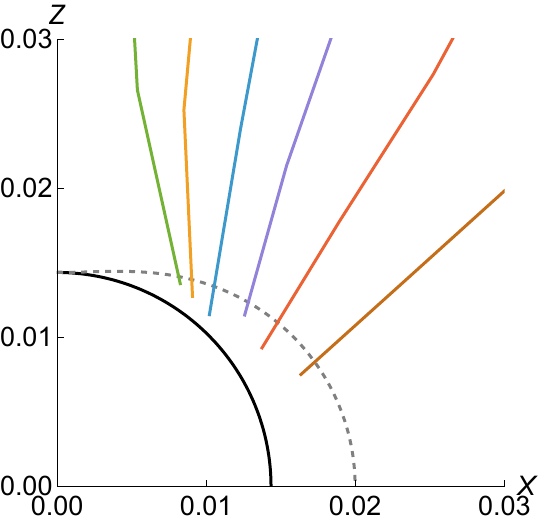}
    \subcaption{$M=0.01,\ a=0.009$}
  \end{minipage}
  \hspace{2mm}
  \begin{minipage}{.30\linewidth}
    \centering
    \includegraphics[width=\linewidth]{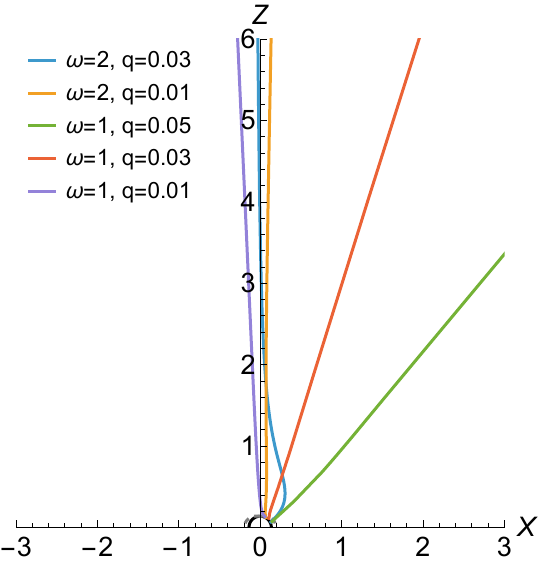}
    \includegraphics[width=\linewidth]{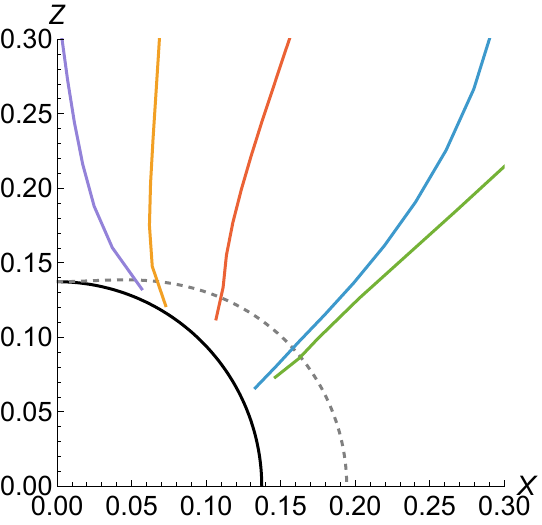}
    \subcaption{$M=0.1,\ a=0.09$}
  \end{minipage}
  \hspace{2mm}
  \begin{minipage}{.30\linewidth}
    \centering
    \includegraphics[width=\linewidth]{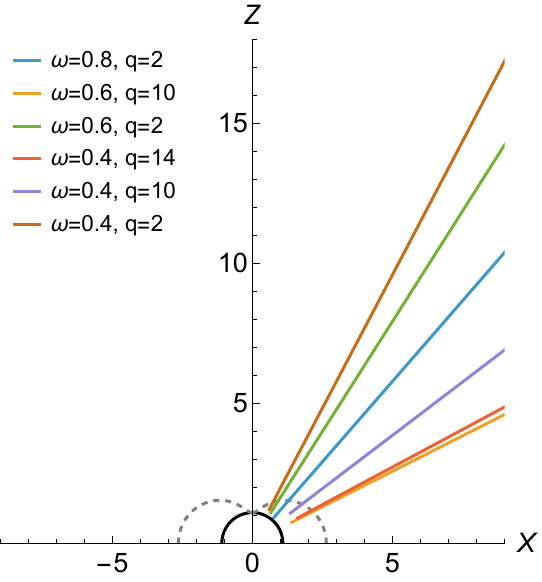}
    \includegraphics[width=\linewidth]{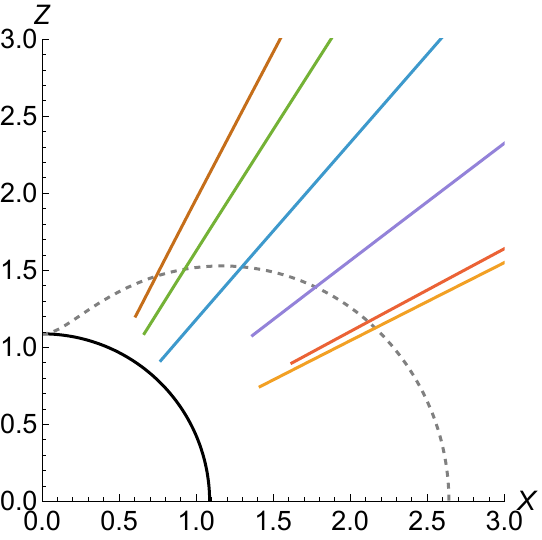}
    \subcaption{$M=2,\ a=0.9$}
  \end{minipage}
  \caption{The string configuration for several parameters of $(\omega,q)$ in the allowed region (Fig.~\ref{fig:allowed_omgq}) and $M,\ a$. The black solid lines and dashed gray lines indicate the event horizon and the ergosurface, respectively. The Cartesian coordinates are defined by $X=r\sin\theta\cos\phi$ and $Z=r\cos\theta$.}
  \label{fig:string_config_XZ}
\end{figure}

\begin{figure}[h]
  \centering
  \begin{minipage}{.30\linewidth}
    \centering
    \includegraphics[width=\linewidth]{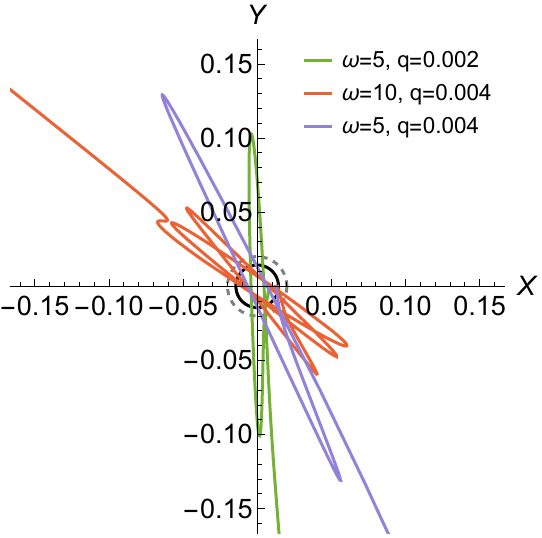}
    \subcaption{$M=0.01,\ a=0.009$}
  \end{minipage}
  \hspace{2mm}
  \begin{minipage}{.30\linewidth}
    \centering
    \includegraphics[width=\linewidth]{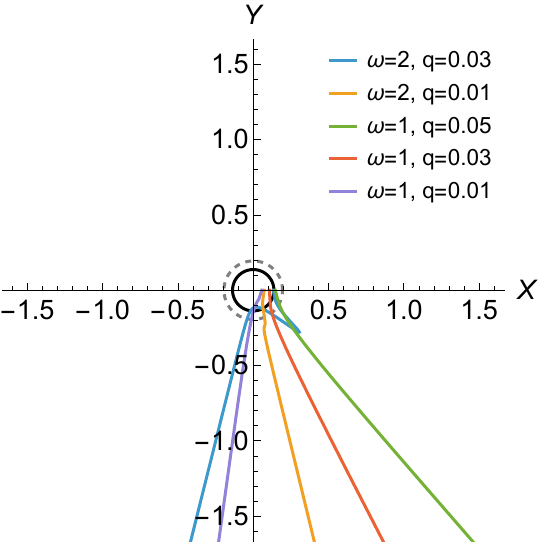}
    \subcaption{$M=0.1,\ a=0.09$}
  \end{minipage}
  \hspace{2mm}
  \begin{minipage}{.30\linewidth}
    \centering
    \includegraphics[width=\linewidth]{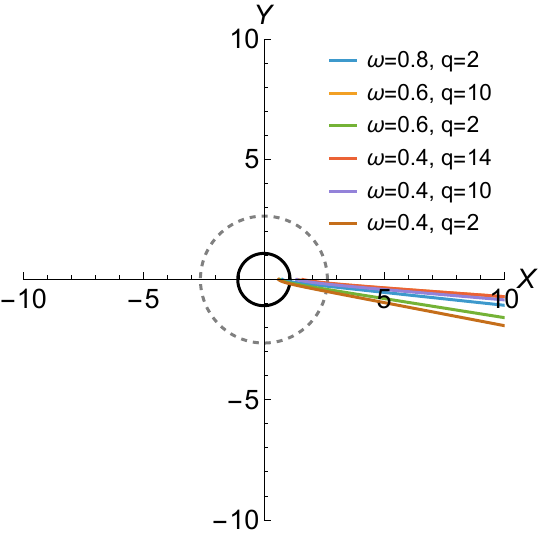}
    \subcaption{$M=2,\ a=0.9$}
  \end{minipage}
  \caption{The top view of the string configuration. The Cartesian coordinates are defined by $X=r\sin\theta\cos\phi$ and $Y=r\sin\theta\sin\phi$.
  }
  \label{fig:string_config_XY}
\end{figure}

The resulting configurations of the strings for several parameters are depicted in Fig.~\ref{fig:string_config_XZ}.
For the small black hole $M=0.01\ll L=1$, the strings behave in the same way as the asymptotically flat case~\cite{Kinoshita:2016lqd}.
They wind around the rotational axis of the black hole and extend infinitely along it.
For the larger black holes $M\gtrsim 0.1$, the strings tend to extend almost radially toward infinity without winding around the axis as they immediately enter the AdS region.
The depicted string endpoints correspond to each light surface and they lie in the ergoregion.
Fig.~\ref{fig:string_config_XY} also shows the top view of some of the strings. Strings can have a twisting configuration at each time only in the small black hole case.
All the string solutions shown in these figures satisfy $\omega q>0$ and extend all the way to the AdS boundary. These results explicitly demonstrate that energy extraction through rotating strings is possible for both small and large Kerr--AdS black holes.

\begin{figure}[h]
  \centering
  \begin{minipage}{.4\linewidth}
    \centering
    \includegraphics[width=\linewidth]{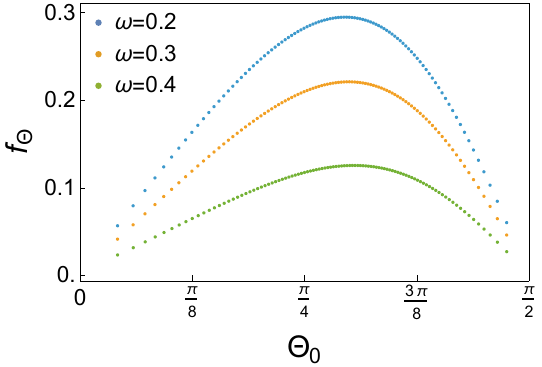}
    \includegraphics[width=\linewidth]{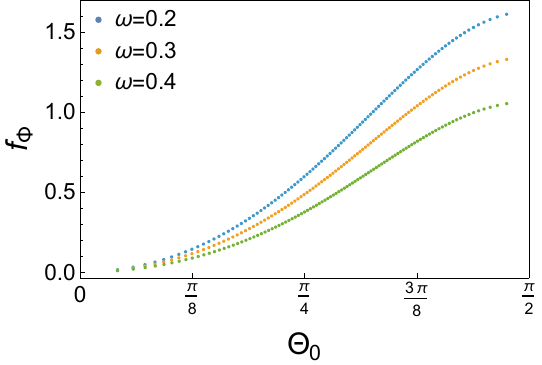}
    \subcaption{$M=2,\ a=0.5$}
  \end{minipage}
  \hspace{2mm}
  \begin{minipage}{.4\linewidth}
    \centering
    \includegraphics[width=\linewidth]{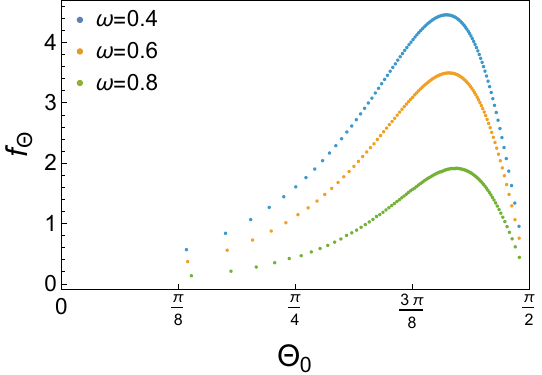}
    \includegraphics[width=\linewidth]{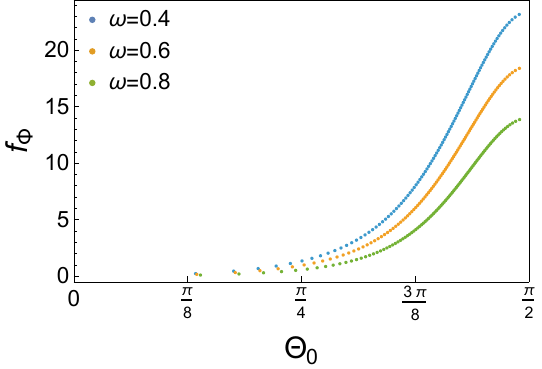}
    \subcaption{$M=2,\ a=0.9$}
  \end{minipage}
  \caption{The forces on quarks in the dual CFT. Here we take the normalization $1/2\pi\alpha'=1$.}
  \label{fig:force}
\end{figure}

For the thermodynamically favored black holes ($r_+>1$), the forces on quarks are shown in Fig.~\ref{fig:force}.
We compute the forces $f_\Theta,f_\Phi$ in Eq.~\eqref{Fformula0} and the angular position $\Theta_0$ on the AdS boundary in Eq.~\eqref{AdSasymptotics} for a given $\omega$ and varying $q$.
We focus on the range $0<\omega<\Omega$ and $0<q<q_\mathrm{max}(\omega)$, where $q_\mathrm{max}(\omega)$ is the value on the upper boundary of the allowed region in Fig.~\ref{fig:allowed_omgq}.
This is the region $\omega q>0$, where positive energy is extracted from the black hole.
The resulting data can be regarded as functions of $q$, $f_\Theta(q), f_\Phi(q), \Theta_0(q)$.
Eliminating $q$ from them, we obtain $f_\Theta(\Theta_0),f_\Phi(\Theta_0)$.
Fig.~\ref{fig:force} shows that $f_\Theta\to 0$ for $\Theta_0\to 0,\pi/2$. 
These behaviors follow from the axial symmetry at the north pole ($\Theta_0=0$) and the reflection symmetry about the equatorial plane ($\Theta_0=\pi/2$), respectively.
Interestingly, $f_\Theta$ is positive throughout the northern hemisphere in the cases shown, indicating that the force exerted by the dual field theory on the quark is directed toward the equatorial plane.

Although a hydrodynamic description of the boundary theory
is not necessarily valid in the parameter range considered here,
the fluid picture may provide a qualitative understanding of
the forces acting on the quark.
This transverse force may originate from the vorticity of the rotating fluid.
Indeed, previous holographic studies have shown that fluid velocity gradients,
including vorticity, can induce a force perpendicular to the relative
velocity between a heavy quark and the fluid \cite{Lekaveckas:2013lha}.
The fact that $f_\Theta$ becomes larger with increasing $a$ is also
consistent with this interpretation.

Let us now turn to the azimuthal component of the force, $f_\Phi$.
In contrast to the conventional drag force, $f_\Phi$ acts in the
direction of the quark's motion.
The rotating thermal state thus transfers energy and angular momentum
to the quark.
This is the manifestation of energy extraction from the black hole
in the dual field theory.
For a given black hole, $f_\Phi$ decreases as $\omega$ increases.
In the fluid picture, this behavior can be naturally understood
in terms of the relative velocity between the quark and the rotating fluid.

\section{Implications for the Blandford--Znajek process}
\label{sec:BZ}

Let us now discuss the implications of our results for the BZ process.
As pointed out in Ref.~\cite{Kinoshita:2017mio}, energy extraction by rotating strings and the BZ process share a common mechanism in which energy and angular momentum are transported through string tension and magnetic tension, respectively.
In both cases, the effective horizon (the inner light surface in force-free electrodynamics) lies within the ergoregion when energy is extracted from the black hole.

The AdS/CFT correspondence allows us to reinterpret this mechanism in terms of the interaction between a rotating strongly coupled fluid and an external heavy quark.
From the viewpoint of the boundary theory, the physical mechanism of energy extraction is quite simple.
When the quark rotates in the same direction as the fluid but at a smaller angular velocity, the drag force acts in the direction of the quark's motion.
By maintaining the angular velocity of the quark below that of the fluid, one can continuously extract rotational energy from the fluid.
A familiar analogy is a stirrer in a cup of rotating coffee: if the stirrer is rotated more slowly than the coffee in the same direction, the coffee does positive work on the stirrer.
Remarkably, the AdS/CFT correspondence relates the energy extraction mechanism analogous to the BZ process to such a familiar hydrodynamic phenomenon.

A holographic interpretation of a vacuum analogue of the
BZ process was previously given in
Ref.~\cite{Jacobson:2017xam}, using Maxwell fields in the rotating
BTZ black hole spacetime.
In contrast to their electromagnetic setup, our formulation
provides a mechanical realization of energy extraction in terms
of the force acting on a localized heavy quark in a rotating
strongly coupled fluid.
This formulation allows us to investigate not only the transfer
of energy and angular momentum but also the transverse force
acting on the quark, which has no counterpart in the
$(1+1)$-dimensional boundary theory of the BTZ black hole.

\section{Summary and discussion}
\label{sec:summary}

In this paper, we have investigated energy extraction from
Kerr--AdS$_4$ black holes through stationary rotating strings
and its holographic interpretation.
The strings extend from the AdS boundary into the black hole
and are characterized by two parameters, the angular velocity
$\omega$ and the conserved quantity $q$.
By analyzing the asymptotic behavior of the strings, we have
derived the forces acting on the boundary quarks and identified
$q$ and $\omega q$ with the angular momentum and energy
extraction rates, respectively, up to the normalization factor
$1/(2\pi\alpha')$.

We have determined the allowed region in the $(\omega,q)$
parameter space by analyzing the effective horizons on the
string worldsheets.
Although the allowed region is obtained from a local analysis
around the effective horizon, we have explicitly constructed
string solutions that extend all the way to the AdS boundary
and extract energy from the black hole.
Such solutions exist for both small and large Kerr--AdS black
holes. 
In particular, in the thermodynamically favored regime, the strings can extend in any directions toward the AdS boundary due the absence of the outer light surface.
We have also shown that the effective horizon must lie within
the ergoregion when energy is extracted from the black hole.

From the viewpoint of the dual field theory, energy extraction
from the black hole corresponds to the transfer of energy and
angular momentum from a rotating strongly coupled fluid to
an external heavy quark.
In contrast to the conventional drag force, the azimuthal
force acts in the direction of the quark's motion and thus
does positive work on the quark.
We have also found that the quark experiences a transverse
force directed toward the equatorial plane in the cases
considered.
This transverse force may be associated with the vorticity
of the rotating fluid.

Since energy extraction by rotating strings and the
BZ process share a common mechanism based on
the transport of energy and angular momentum through tension,
our results provide a holographic perspective on the physics
underlying the BZ process.
In particular, the AdS/CFT correspondence relates this
gravitational phenomenon to a familiar hydrodynamic phenomenon
in which a rotating fluid does positive work on an external
object rotating at a smaller angular velocity.
Our study thus establishes a connection between energy
extraction from rotating black holes and the dynamics of
heavy quarks in rotating strongly coupled fluids.

There are two interesting directions for future work.
The first is to investigate the stability of the stationary rotating
strings constructed in this paper.
In particular, given the qualitative difference in the string
configurations between small and large Kerr--AdS black holes,
it would be interesting to see how their stability depends on
the size of the black hole.
The second is to investigate the maximum rate of energy extraction.
For asymptotically flat Kerr black holes, a universal upper bound
on the energy extraction rate has been obtained in Ref.\cite{Igata:2018kry}.
In the Kerr--AdS case, however, the presence of an additional
length scale makes the situation more nontrivial.
It would be interesting to explore whether a similar universal
bound exists in the Kerr--AdS case.

\section*{Acknowledgments}
We would like to thank Shunichiro Kinoshita and Takahisa Igata
for valuable discussions and helpful comments.
The work of Y.K. is supported by JSPS Grant-in-Aid for Scientific Research Number JP23KK0048.

\appendix

\section{Ward-Takahashi identity}
\label{sec:WTI}

In this appendix, we derive the relation between the divergence of the boundary stress tensor and the force acting on the quark, i.e., a Ward–Takahashi identity (see, e.g., Refs.~\cite{Balasubramanian:1999re,Ashtekar:1999jx,deHaro:2000vlm,Skenderis:2002wp,Ishii:2022lwc}).

The total bulk action, consisting of the Einstein–Hilbert term and the fundamental string in asymptotically AdS$4$ spacetime, is given by
\begin{equation}
S = \frac{1}{2\kappa^2}\int d^4x \sqrt{-g} (\mathcal{R}+6)
-\frac{1}{2\pi\alpha'}\int d\tau d\sigma \sqrt{-h} + S_\text{bdry}\ ,
\label{fullaction}
\end{equation}
where $\mathcal{R}$ is the Ricci scalar and $h_{ab}$ is the induced metric on the string worldsheet.
The boundary term $S_\text{bdry}$ includes the standard gravitational boundary contributions, such as the Gibbons–Hawking term and holographic counterterms~\cite{Brown:1992br,Balasubramanian:1999re}, as well as the counterterm associated with the string worldsheet~\cite{Gutiez:2020sxg}.
In the main text, we work in the probe limit of the fundamental string, i.e., $\kappa \to 0$.
Here, however, we keep $\kappa$ finite in order to capture the energy variation induced by the presence of the fundamental string.
As will become clear below, it is not necessary to explicitly solve for the backreaction of the string on the background geometry.

Let us denote the induced metric on the timelike surface near the AdS boundary at $R = 1/\epsilon$ by $H_{ij}$.
Since $H_{ij}$ diverges in the limit $\epsilon \to 0$, we introduce the rescaled induced metric that remains finite at the AdS boundary as
\begin{equation}
\gamma_{ij} = \lim_{\epsilon\to 0} \epsilon^2 H_{ij}\big|_{R=1/\epsilon}\ .
\end{equation}
We assume that the endpoint of the string lies on the AdS boundary, and denote its trajectory by $x^i = X^i(\tau)$, where $\tau$ is the proper time along the endpoint worldline.
We then regard the bulk on-shell action \eqref{fullaction} as a functional of $\gamma^{ij}$ and $X^i(\tau)$.

The boundary stress tensor $T_{ij}$ and the force acting on the quark $f_i(\tau)$ are defined as
\begin{equation}
 T_{ij}= -\frac{2}{\sqrt{-\gamma}}\frac{\delta S}{\delta \gamma^{ij}}\ ,\quad
 f_i(\tau)  = \frac{\delta S}{\delta X^i}\ .
\end{equation}
The general variation of the on-shell action can then be written as
\begin{equation}
\delta S = \int d^3x \sqrt{-\gamma}\left[-\frac{1}{2}T_{ij} \delta \gamma^{ij}\right]
+\int d\tau f_i(\tau) \delta X^i(\tau)\ ,
\label{deltaS}
\end{equation}
We consider the coordinate transformation $\delta_\textrm{diff}$ defined by
\begin{equation}
\delta_\textrm{diff} \gamma^{ij} = -\nabla^i \xi^j - \nabla^j \xi^i\ ,\quad \delta_\textrm{diff} X^i(\tau) = -\xi^i(X(\tau))\ ,
\end{equation}
where $\xi^i(x)$ is an arbitrary vector field. Under this coordinate transformation, the variation of the on-shell action becomes
\begin{equation}
\begin{split}
\delta_\textrm{diff} S &= -\int d^3x \sqrt{-\gamma}\, \xi^i \nabla^j  T_{ij} 
-\int d\tau  f_i(\tau) \xi^i(X(\tau))\\
&=-\int d^3x \sqrt{-\gamma}\left[
\nabla^j  T_{ij} 
+
\int d\tau \frac{\delta^{(3)}(x-X(\tau))}{\sqrt{-\gamma}}f_i(\tau)
\right]\xi^i\ .
\end{split}
\label{deltaSdiff}
\end{equation}
From the diffeomorphism invariance of the on-shell action, $\delta_\textrm{diff} S = 0$, we obtain
\begin{equation}
\nabla^j  T_{ij} 
=-\int d\tau \frac{\delta^{(3)}(x-X(\tau))}{\sqrt{-\gamma}}f_i(\tau)\ .
\label{dTeq}
\end{equation}

Let us consider the case where the boundary metric is given by the Einstein static universe,
\begin{equation}
\gamma_{ij}dx^i dx^j =-dT^2+d\Omega^2\ , \quad d\Omega^2=d\Theta^2+\sin^2\Theta\, d\Phi^2\ .
\end{equation}
We introduce a Killing vector $K^i$ of the above spacetime, which will later be identified with those generating time translations and rotations, such as $\partial_T$ and $\partial_\Phi$. 
Multiplying Eq.~(\ref{dTeq}) by $K^i$ and integrating over the region bounded by $T=T_1$ and $T=T_2\ (T_2>T_1)$, we obtain, by virtue of Gauss's theorem,
\begin{equation}
\int d\Omega\,  T_{ij} K^i n^j \Big|_{T=T_1}^{T=T_2}
= \int_{\tau_1}^{\tau_2} d\tau\, f_i(\tau) K^i\ ,
\end{equation}
where $n^i = (\partial_T)^i$ is the unit normal vector to the hypersurface of constant $T$. 
The boundary times are related to the worldline parameter as $T_1 = T(\tau_1)$ and $T_2 = T(\tau_2)$.
We define the charge associated with a Killing vector $K^i$ as
\begin{equation}
Q_K\equiv \int d\Omega \,  T_{ij} K^i n^j \ .
\end{equation}
Then, from the above relation, we obtain
\begin{equation}
\frac{dQ_K}{dT}= \frac{d\tau}{dT} \, f_i(\tau)  K^i \ .
\end{equation}
We define the energy $E$ and the angular momentum $J$ as
\begin{equation}
E=Q_{\partial_T}\ ,\quad J=-Q_{\partial_\Phi}\ .
\end{equation}
Then, their time evolution is given by
\begin{equation}
\frac{dE}{dT}=\frac{d\tau}{dT} \,  f_T(\tau) \ ,\quad 
\frac{dJ}{dT}=-\frac{d\tau}{dT} \, f_\Phi(\tau)\ .
\end{equation}

\section{Forces on quarks and asymptotic expansions at infinity}
\label{sec:force_app}

We consider a fundamental string in the asymptotic region of asymptotically AdS spacetime, namely the region where the metric is given by
\begin{align}
ds^2 = -(1+R^2)dT^2 + \frac{dR^2}{1+R^2}
+ R^2(d\Theta^2+\sin^2\Theta\, d\Phi^2).
\end{align}
The action for a string whose endpoints lie on the AdS boundary is given by
\begin{equation}
\begin{split}
    &S=S_\textrm{NG}+S_\text{ct}\ ,\\
&S_\text{NG}=-\frac{1}{2\pi \alpha'}\int d^2 \sigma \sqrt{-h}\ ,\quad
S_\text{ct}=\frac{1}{2\pi \alpha'}\int_C ds\big|_{R=1/\epsilon}\ ,
\end{split}
\label{SNGSct}
\end{equation}
where a cutoff has been introduced at $R=1/\epsilon$.
The boundary term $S_\text{ct}$ in the above expression is a counterterm introduced to remove the divergence of the on-shell action. Here, $ds|_{R=1/\epsilon}$ denotes the line element of the trajectory of the string endpoint on the timelike hypersurface specified by $R=1/\epsilon$, and $C$ represents the curve corresponding to the worldline of the endpoint.
If the endpoint trajectory is parametrized by $\lambda$, it is given by
\begin{align}
ds\big|_{R=1/\epsilon}
=
d\lambda
\sqrt{
-H_{ij}
\frac{dx^i}{d\lambda}
\frac{dx^j}{d\lambda}
},
\end{align}
where $H_{ij}$ is the induced metric at $R=1/\epsilon$,
\begin{align}
H_{ij}dx^i dx^j
=
\frac{1}{\epsilon^2}
\left(
-(1+\epsilon^2)dT^2
+d\Theta^2
+\sin^2\Theta\, d\Phi^2
\right).
\end{align}

Here, we consider the most general motion of the string without imposing any symmetry conditions. We first derive a general formula for the force acting on the quark, and then apply it to the case with helical symmetry considered in the main text.
Adopting $(T,R)$ as the coordinates on the string worldsheet and describing the motion of the string by two functions, $\Theta=\Theta(T,R)$ and $\Phi=\Phi(T,R)$, the action is given by
\begin{equation}
\begin{split}
&S_\text{NG} = \int dTdR \mathcal{L}_\text{NG}\ ,\\
&\mathcal{L}_\text{NG}=
-\frac{1}{2\pi\alpha'} \bigg[
\left(
\frac{1}{R^2+1}
+R^2\left(
{\Theta'}^2
+\sin^2\Theta\,{\Phi'}^2
\right)
\right)\\
&\qquad\times\left(
R^2+1
-R^2\left(
\dot{\Theta}^2
+\sin^2\Theta\,\dot{\Phi}^2
\right)
\right)
+R^4
\left(
\Theta'\dot{\Theta}
+\sin^2\Theta\,\Phi'\dot{\Phi}
\right)^2
\bigg]^{1/2}\ ,
\end{split}
\label{SNGLNG}
\end{equation}
and 
\begin{equation}
S_\text{ct} =\int dT \mathcal{L}_\text{ct}\ ,\quad
\mathcal{L}_\text{ct}
=\frac{1}{2\pi \alpha' \epsilon}\left(
1+\epsilon^2
-\dot{\Theta}^2
-\sin^2\Theta\,\dot{\Phi}^2
\right)^{1/2}\bigg|_{R=1/\epsilon}\ ,
\label{SctLct}
\end{equation}
where the dot denotes differentiation with respect to $T$, while the prime denotes differentiation with respect to $R$. (In the main text, a prime denotes differentiation with respect to $\sigma$. In this appendix alone, however, it denotes differentiation with respect to $R$.)
Substituting
\begin{equation}
\begin{split}
\Theta(T,R)
&=
\Theta_0(T)
+\frac{\Theta_1(T)}{R}
+\frac{\Theta_2(T)}{R^2}
+\frac{\Theta_3(T)}{R^3}
+\cdots ,
\\
\Phi(T,R)
&=
\Phi_0(T)
+\frac{\Phi_1(T)}{R}
+\frac{\Phi_2(T)}{R^2}
+\frac{\Phi_3(T)}{R^3}
+\cdots ,
\end{split}
\label{ThetaPhiexpand}
\end{equation}
into the equations of motion derived from the above action, and determining the expansion coefficients order by order near $R=\infty$, we obtain 
\begin{equation}
\begin{split}
&\Theta_1=\Phi_1=0\ ,\\
&\Theta_2=-\frac{
\ddot{\Theta}_0-\sin\Theta_0\,\dot{\Phi}^{\,2}_0\cos\Theta_0
}{
2\left(1
-\dot{\Theta}^{\,2}_0
-\sin^2\Theta_0\,\dot{\Phi}^{\,2}_0
\right)
}\ ,\quad
\Phi_2=-\frac{\ddot{\Phi}_0+
2\dot{\Phi}_0\dot{\Theta}_0\cot\Theta_0
}{
2\left(1-\dot{\Theta}^{\,2}_0
-\sin^2\Theta_0\,\dot{\Phi}^{\,2}_0
\right)
}\ .
\end{split}
\label{asympsol}
\end{equation}
The coefficients $\Theta_0$, $\Theta_3$, $\Phi_0$, and $\Phi_3$ are not determined by the asymptotic expansion. The remaining expansion coefficients can be expressed in terms of these quantities.

Let us consider the variation of the action under infinitesimal changes
$(\delta\Theta_0(T),\delta\Phi_0(T))$ of the string endpoint coordinates
$(\Theta_0(T),\Phi_0(T))$. Using the Euler--Lagrange equations, the variation of
$S_{\rm NG}$ reduces to a boundary term,
\begin{equation}
\delta S_{\rm NG}
=
\int dT\,
\left.
\frac{\partial \mathcal{L}_{\rm NG}}{\partial X^{a\,\prime}}
\,\delta X^a
\right|_{R=1/\epsilon}\ ,
\end{equation}
where $X^a=(\Theta,\Phi)$. 
The variation of the counterterm is given by
\begin{align}
\delta S_{\rm ct}
=
\int dT\,
\left.
\left[
-\left(
\frac{\partial \mathcal{L}_{\rm ct}}{\partial \dot{X}^a}
\right)^{\!\cdot}
+
\frac{\partial \mathcal{L}_{\rm ct}}{\partial X^a}
\right]
\delta X^a
\right|_{R=1/\epsilon}.
\end{align}
Substituting the explicit forms of the action, Eqs.~\eqref{SNGLNG} and \eqref{SctLct}, into the above expressions, together with the asymptotic expansions in Eq.~\eqref{ThetaPhiexpand} and the asymptotic solution in Eq.~\eqref{asympsol}, we find that the variation of the action is given by
\begin{multline}
    \delta S=\delta (S_\text{NG}+S_\text{ct})=\frac{3}{2\pi \alpha'}\int \frac{dT}{\sqrt{1-\dot{\Theta}_0^2-\sin^2\Theta_0 \dot{\Phi}_0^2}}\\
    \times \big\{[
(1-\dot{\Phi}^2_0\sin^2\Theta_0)\Theta_3
+\dot{\Theta}_0\,\dot{\Phi}_0 \sin^2\Theta_0 \Phi_3] \delta \Theta_0\\
+[\dot{\Theta}_0 \dot{\Phi}_0 \sin^2\Theta_0 \Theta_3
+(1-\dot{\Theta}^2_0)\sin^2\Theta_0\Phi_3]\delta\Phi_0\big\}\ .
\end{multline}
Therefore, the ``two-force'' acting on the quark,
$\bm{F}=(F_\Theta,F_\Phi)$,
is obtained from the variation of the action as 
\begin{equation}
\begin{split}
    &F_\Theta=\frac{\delta S}{\delta \Theta_0}=\frac{3}{2\pi \alpha'}\frac{(1-\dot{\Phi}^2_0\sin^2\Theta_0)\Theta_3
+\dot{\Theta}_0\,\dot{\Phi}_0 \sin^2\Theta_0 \Phi_3}{\sqrt{1-\dot{\Theta}_0^2-\sin^2\Theta_0 \dot{\Phi}_0^2}}\ ,\\
&F_\Phi=\frac{\delta S}{\delta \Phi_0}=\frac{3}{2\pi \alpha'}\frac{\dot{\Theta}_0 \dot{\Phi}_0 \sin^2\Theta_0 \Theta_3
+(1-\dot{\Theta}^2_0)\sin^2\Theta_0\Phi_3}{\sqrt{1-\dot{\Theta}_0^2-\sin^2\Theta_0 \dot{\Phi}_0^2}}\ ,
\end{split}
\end{equation}
The covariant force $f_i$ $(i=T,\Theta,\Phi)$ is expressed in terms of the spatial force $F_a$ $(a=\Theta,\Phi)$ as 
\begin{equation}
    f_T=-u^a F_a,\quad
    f_a=u^T F_a\ ,
\end{equation}
where $u^i=dx^i/d\tau$ is the three-velocity.

In the setup considered in the main text, $\Theta_0=\mathrm{const.}$ and $\Phi_0=\omega T$. Therefore, the spatial force (2-force) becomes
\begin{equation}
\begin{split}
    &F_\Theta=\frac{3}{2\pi \alpha'}\sqrt{1-\omega^2\sin^2\Theta_0}\Theta_3\ ,\\
&F_\Phi=\frac{3}{2\pi \alpha'}\frac{
\sin^2\Theta_0\Phi_3}{\sqrt{1-\omega^2\sin^2\Theta_0}}\ .
\end{split}
\end{equation}
Furthermore, since the three-velocity of the string endpoint is 
\begin{equation}
    u^i=\frac{(1,0,\omega)}{\sqrt{1-\omega^2\sin^2\Theta_0}}\ ,
\end{equation}
the covariant force is given by
\begin{equation}
\begin{split}
    &f_T=-\frac{3}{2\pi \alpha'}\frac{\omega
\sin^2\Theta_0\Phi_3}{1-\omega^2\sin^2\Theta_0}
    \ ,\\
    &f_\Theta = 
    \frac{3}{2\pi \alpha'}\Theta_3\ ,\\
&f_\Phi=\frac{3}{2\pi \alpha'}\frac{
\sin^2\Theta_0\Phi_3}{1-\omega^2\sin^2\Theta_0}\ .
\end{split}
\label{Fformula1}
\end{equation}
One can find the relation:
\begin{equation}
    f_T = -\omega f_\Phi\ .
\end{equation}
We henceforth focus only on $f_\Theta$ and $f_\Phi$.

In Eq.~(\ref{expand}), $\theta$ and $\varphi$ are asymptotically expanded in terms of $r$. On the other hand, in order to compute the force using the formula~(\ref{Fformula1}), it is necessary to asymptotically expand $\Theta$ and $\Phi$ in terms of $R$, as in Eq.~(\ref{ThetaPhiexpand}), and determine their expansion coefficients. The correspondence between these expansion coefficients can be obtained from the coordinate transformation~(\ref{nonrot}) as
\begin{equation}
\begin{split}
    &\cos\Theta_0 = \left( \frac{\Xi}{\Delta_{\theta_0}} \right)^{1/2}\cos\theta_0\ ,\quad 
    \Theta_2 = \frac{1}{\sqrt{\Xi}}\left(\theta_2+\frac{a^2}{4}\sin 2\theta_0\right)\ ,\\
    &\Theta_3 = \frac{\sqrt{\Delta_{\theta_0}}}{\Xi}\theta_3\ ,\quad
    \Phi_0=\omega t + \varphi_0\ ,\quad 
    \Phi_3=\left(\frac{\Delta_{\theta_0}}{\Xi}\right)^{3/2}\varphi_3\ .
    \end{split}
\label{AdSasymptotics}
\end{equation}
Substituting the above relation into the formula~(\ref{Fformula1}), we obtain
\begin{equation}
\begin{split}
    &f_\Theta = 
    \frac{3}{2\pi \alpha'} \frac{\sqrt{\Delta_{\theta_0}}}{\Xi}\theta_3\ ,\\
&f_\Phi=\frac{3}{2\pi \alpha'}\left(\frac{\Delta_{\theta_0}}{\Xi}\right)^{3/2}\frac{
\sin^2\theta_0\varphi_3}{\Delta_{\theta_0}-\omega^2\sin^2\theta_0}
=\frac{1}{2\pi \alpha'}
\frac{q}{\sqrt{1-\omega^2\sin^2\theta_0/\Delta_{\theta_0}}
} \ ,\\
&f_T= -\omega f_\Phi\ .
\end{split}
\label{Fformula2}
\end{equation}
In the last equality of the second equation, we used Eq.~(\ref{varphiexpand}), in which $\varphi_3$ is expressed in terms of the conserved quantity $q$.

\section{Effective horizons and ergoregions}
\label{sec:effergo}

Intuitively, energy extraction from a rotating black hole requires negative energy to flow into the black hole along the string. Since negative-energy states can exist only within the ergoregion, one expects that the effective horizon on the string worldsheet must lie inside the ergoregion for energy extraction to occur. In this appendix, we show explicitly that energy extraction indeed implies that the effective horizon is located inside the ergoregion.

To demonstrate this, we write the Kerr--AdS metric in the form
\begin{equation}
ds^2 = g_{tt}dt^2 + 2g_{t\phi}dt\,d\phi
+ g_{\phi\phi}d\phi^2
+ g_{rr}dr^2 + g_{\theta\theta}d\theta^2 \ .
\end{equation}
In the Einstein static universe coordinates $(T,R,\Theta,\Phi)$,
the time-time component of the metric is given by
\begin{equation}
g_{TT}=g_{tt}-2a g_{t\phi}+a^2g_{\phi\phi} \ .
\label{gTT}
\end{equation}
The ergoregion is defined by $g_{TT}>0$,
where the Killing vector $\partial_T$ becomes spacelike.

For the stationary rotating string described by Eq.~(\ref{embbeding}),
the components of the induced worldsheet metric are given by
\begin{align}
h_{tt} &= g_{tt} + 2(\omega-a)g_{t\phi}
+ (\omega-a)^2g_{\phi\phi} \ ,\label{htt_by_g}\\
h_{t\sigma} &= \left[g_{t\phi}
+ (\omega-a)g_{\phi\phi}\right]\varphi' \ ,\\
h_{\sigma\sigma} &= g_{rr}r'^2
+ g_{\theta\theta}\theta'^2
+ g_{\phi\phi}\varphi'^2 \ .
\end{align}
Here, a prime denotes differentiation with respect to $\sigma$.
The Nambu--Goto Lagrangian density is defined by
\begin{equation}
\mathcal{L}=-\sqrt{h_{t\sigma}^2-h_{tt}h_{\sigma\sigma}} \ .
\end{equation}
The conserved angular momentum flux $q$ is defined by
the canonical momentum conjugate to $\varphi$ as
\begin{equation}
q=\frac{\partial\mathcal{L}}{\partial\varphi'}
=\frac{1}{\mathcal{L}}
\left(
h_{t\sigma}\frac{\partial h_{t\sigma}}{\partial\varphi'}
-\frac{h_{tt}}{2}\frac{\partial h_{\sigma\sigma}}{\partial\varphi'}
\right)\ .
\end{equation}
We now evaluate this conserved quantity at the effective horizon,
where $h_{tt}=0$.
The affine condition $h_{t\sigma}^2-h_{tt}h_{\sigma\sigma}=1$
implies that $h_{t\sigma}=1$ at the effective horizon
for the black-hole-type branch.
Using $\mathcal{L}=-1$, which follows from the affine condition,
we obtain
\begin{equation}
q=-\left.\frac{\partial h_{t\sigma}}{\partial\varphi'}\right|_h
=-\left[g_{t\phi}+(\omega-a)g_{\phi\phi}\right]_h \ . \label{q_at_effhor}
\end{equation}
Here, the subscript $h$ denotes evaluation at the effective horizon.
Using $h_{tt}=0$ in Eq.~\eqref{htt_by_g} and
Eq.~\eqref{q_at_effhor} to eliminate $g_{tt}$ and $g_{t\phi}$
from Eq.~\eqref{gTT}, we obtain
\begin{equation}
\left.g_{TT}\right|_h
=2\omega q+\left.\omega^2 g_{\phi\phi}\right|_h \ .
\end{equation}
Since $g_{\phi\phi}>0$,
energy extraction ($\omega q>0$) implies
$\left.g_{TT}\right|_h>0$.
Therefore, the effective horizon must lie inside the ergoregion.

\section{Absence of a light cylinder}
\label{sec:lightcylinder}
A light surface is a hypersurface on which the helical Killing vector $\xi$ becomes null.
In Refs.~\cite{Kinoshita:2016lqd,Igata:2018kry}, the structure of the light surfaces in the asymptotically flat Kerr spacetime are studied in detail.
It was revealed that there can be two light surfaces for a given $\omega$; one is the spherical light surface surrounding the black hole and the other one is an outer cylindrical surface surrounding the rotational axis of the spacetime.
Here we show the absence of the light cylinder for energy-extracting strings in the thermodynamically
favored case, $r_+>1$, of the Kerr-AdS spacetime.

\begin{figure}[h]
  \centering
  \begin{minipage}{.40\linewidth}
    \centering
    \includegraphics[width=\linewidth]{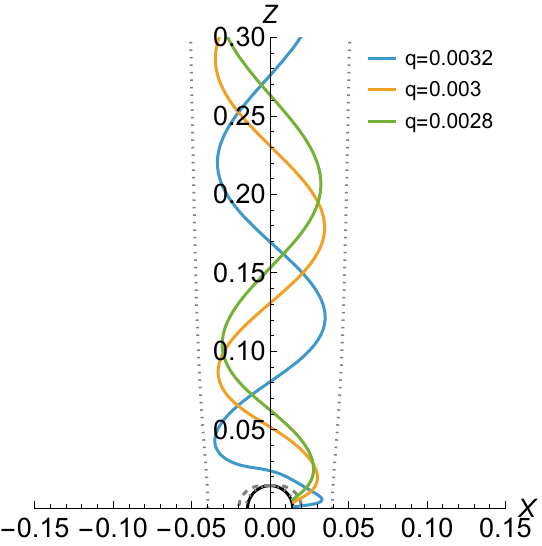}
    \includegraphics[width=\linewidth]{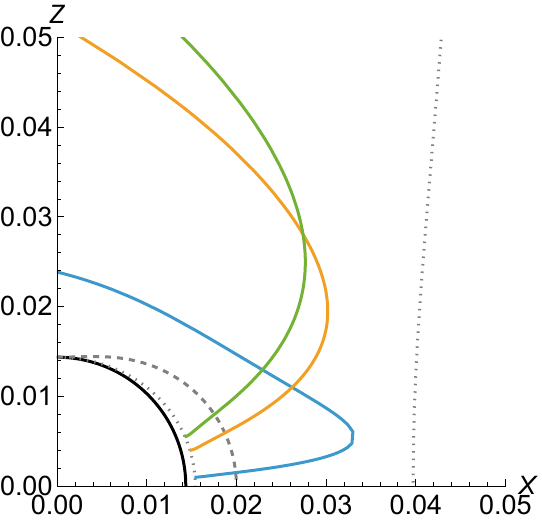}
    \subcaption{$M=0.01,\ a=0.009,\ \omega=20$}
    \label{fig:light_surface_small}
  \end{minipage}
  \hspace{2mm}
  \begin{minipage}{.40\linewidth}
    \centering
    \includegraphics[width=\linewidth]{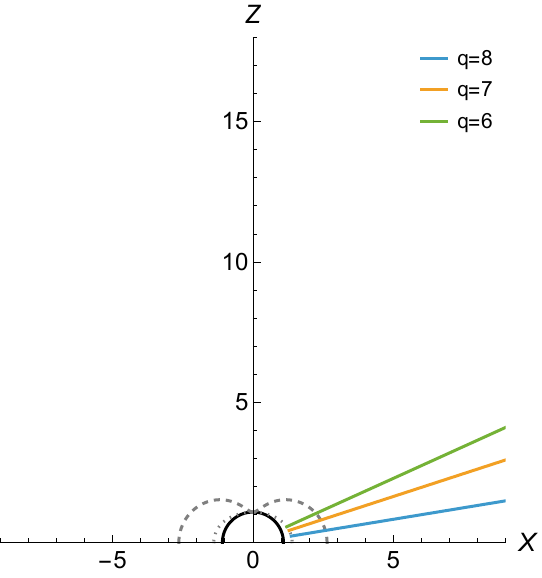}
    \includegraphics[width=\linewidth]{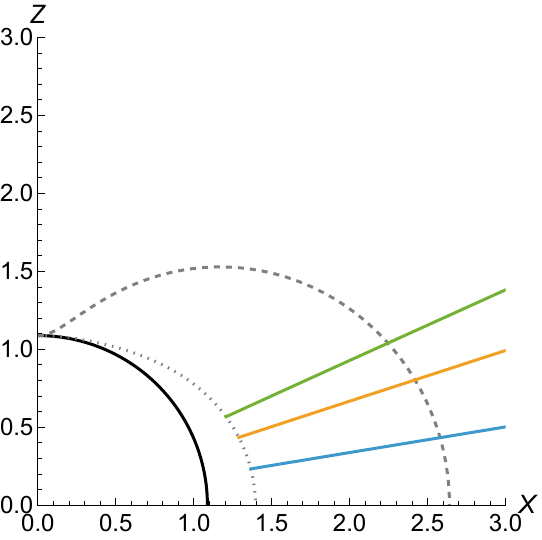}
    \subcaption{$M=2,\ a=0.9,\ \omega=0.8$}
    \label{fig:light_surface_large}
  \end{minipage}
  \caption{The typical light surface structure and string configuration for $r_+<1$ (Left) and $r_+>1$ (Right). The light surface is depicted by the dotted curve, where the horizon and ergo surface is by the solid and dashed curves, respectively.}
  \label{fig:light_surface}
\end{figure}

\begin{figure}[h]
  \centering
  \includegraphics[width=0.3\linewidth]{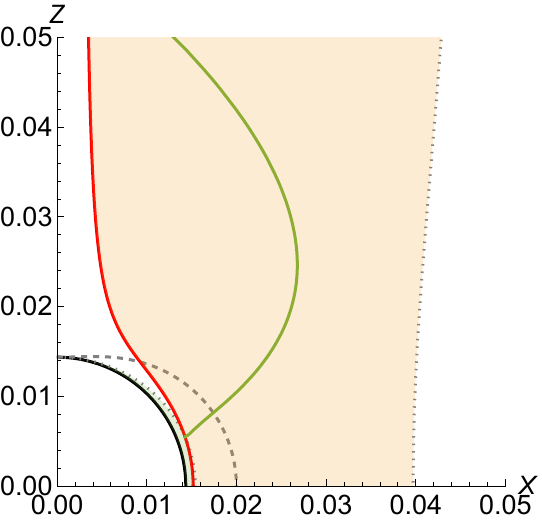}
  \includegraphics[width=0.3\linewidth]{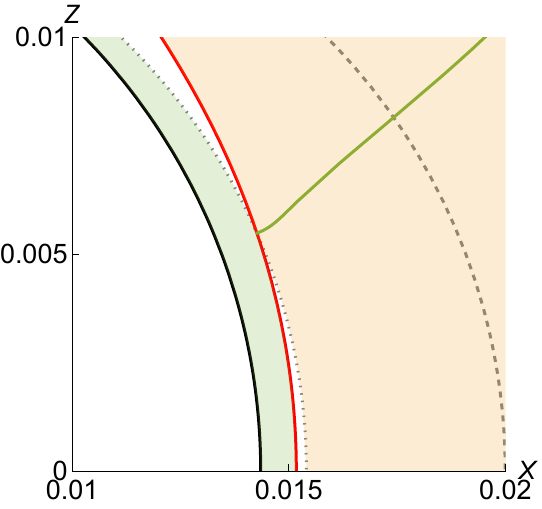}
  \caption{The allowed region for the string ($q=0.0028$) of Fig.~\ref{fig:light_surface_small}. The colored regions are for $F>0$ and $K>0$ (orange) and $F<0$ and $K<0$ (green). The solid red line is the centrifugal barrier $K=0$. The string can be extended into the inner allowed region by passing through the intersection, i.e., the effective horizon.}
  \label{fig:allowedXZ}
\end{figure}

In Sec.~\ref{sec:stringconfig}, we have seen that the string configuration resembles that of the asymptotically flat case if $M\ll1,a\ll1$.
For $M=0.01, a=0.009$ and $\omega=20$ for example, there are two light surfaces as in Fig.~\ref{fig:light_surface_small}.
The strings are extended outwardly starting at the inner spherical light surface, however, they are totally confined in the outer light cylinder.
This confinement can be understood as follows.
From Eqs.~\eqref{affin_cond} and \eqref{qdef}, we have
\begin{align}
    \frac{r'{}^2}{\Delta} + \frac{\theta'{}^2}{\Delta_\theta}
=\frac{K}{F\rho^2},\quad K(r,\theta)=1-\frac{\Xi^2q^2}{\Delta\Delta_\theta\sin^2\theta}.
\end{align}
Since the left-hand side is non-negative, the allowed region in $(r,\theta)$-plane for a string distribution is given by $F>0$ and $K>0$ or $F<0$ and $K<0$.
So, the string should be confined in the boundaries, a light surface $F=0$ and a centrifugal barrier $K=0$~\cite{Igata:2018kry}.
For the strings we have investigated so far, the inner boundary of the allowed region consists of the spherical light surface and the centrifugal barrier, and the intersection $F=K=0$ corresponds to the effective horizon $(r_h,\theta_h)$ since $K=0$ is equivalent to Eq.~\eqref{q_at_h}.
The outer light cylinder works as the outer boundary for the allowed region (Fig.~\ref{fig:allowedXZ}).
\footnote{See also Ref.~\cite{Igata:2018kry} for the exhaustive analysis in the asymptotically flat case.}

On the other hand, in the thermodynamically favored case, $M=2,a =0.9$ for example, there is no outer light cylinder and therefore strings seem to extend toward any point of the AdS boundary (Fig.~\ref{fig:light_surface_large}).
We can see that this is generically true for $r_+>1$ as follows.

As in Fig.~\ref{fig:allowed_omgq}, the allowed range of $\omega$ is $0<\omega<\Omega$ for positive energy extraction.
For $r_+>1$ and $a<1$, we have
\begin{align}
    1-\Omega=\frac{(1-a)(r_+^2-a)}{r_+^2+a^2}>0.
\end{align}
Then we have $0<\omega<\Omega<1$.
We also have 
\begin{align}
    F(r_+,\theta)=-\frac{1}{\rho^2}\left(a-\frac{(\omega-a)(r_+^2+a^2)}{\Xi}\right)^2\Delta_\theta\sin^2\theta<0
\end{align}
for $0<\theta<\pi$ and
\begin{align}
    \partial_rF(r,\theta)=&\frac{2r}{\Xi}\left[(1-a^2)\cos^2\theta+(1-\omega^2)\sin^2\theta\right]\nonumber\\
    &+\frac{2M(r^2-a^2\cos^2\theta)}{\Xi^2\rho^4}\left(\Delta_\theta-a \omega\sin^2\theta\right)^2>0
\end{align}
for $r>r_+>1$. Since $F\to+\infty$ as $r\to\infty$,
the radius of the light surface is uniquely
determined for each $\theta$.
Therefore, in the presence of the spherical light surface, an outer light cylinder does not exist and strings can, in principle,  extend toward any point of the AdS boundary.

\bibliography{refs}

\end{document}